\documentclass[conference]{IEEEtran}

\usepackage{amsmath}
\usepackage{amsfonts}
\usepackage{graphicx}
\usepackage{booktabs}
\usepackage[caption=false,font=footnotesize]{subfig}
\usepackage{cite}
\usepackage{url}
\usepackage[hidelinks]{hyperref}

\begin{document}
\pagestyle{plain}

\title{Building Trust in Large Language Model-Generated Congestion Control at Scale with Fidelity-Preserving Evaluation}

\author{
\IEEEauthorblockN{Mingrui Zhang, Hamid Bagheri, and Lisong Xu}
\IEEEauthorblockA{University of Nebraska-Lincoln\\
Lincoln, Nebraska, USA\\
mzhang23@huskers.unl.edu, bagheri@unl.edu, xu@unl.edu}
}

\maketitle
\thispagestyle{plain}

\begin{abstract}
Large language models (LLMs) can rapidly generate executable algorithms, while building trust in these executable algorithms requires behavioral evidence of how they perform across operating environments.
We study this problem for LLM-generated congestion control algorithms (CCAs).
Exhaustively collecting such evidence across generated candidate CCAs and operating environments is expensive, making evaluation a bottleneck in the design loop.
We observe a family resemblance among candidates produced in the same generation round, where most candidates exhibit substantial shared behavioral structure across operating environments.
Our key insight is that evaluation can reuse evidence for this shared behavior and focus the limited measurement budget on candidate-specific differences.
Based on this insight, we build EvalTransfer, which fully evaluates selected source candidates, probes each target in a small subset of environments, and reconstructs the target evidence by combining a source-derived component with predicted target-specific residuals.
It also builds a behavioral evidence reuse probe mechanism to detect unsuitable reuses.
We built a fully measured dataset with approximately 952,560 evaluations and evaluate EvalTransfer on that.
Compared with the best prior methods, EvalTransfer reduces emulation cost by 37--55\% to achieve the same ranking fidelity, and by 50--80\% to achieve the same profile reconstruction fidelity.

\end{abstract}


\section{Introduction}

Research on trustworthy large language models (LLMs) has mostly examined the model and the content it generates, asking whether its answers are truthful, robust, safe, and fair~\cite{liang2023holistic,wang2023decodingtrust,huang2024position}. For generated code, the focus has been functional correctness and security at generation time~\cite{chen2021evaluating,10.1145/3610721}. However, LLM-generated programs are increasingly deployed in real systems, where trustworthiness depends on how a program performs while running. Such system-level behavior remains underexplored in existing generative-AI safety evaluation~\cite{rauh2024gaps}.

In this paper, we study this problem for congestion control algorithms (CCAs), which recent work has begun to generate or optimize with LLMs~\cite{he2025congestion_arxiv,11718868,Zhang_2025_towardsnonexpertccc,rozenschiff2026gencc}. A CCA decides how fast an Internet host transmits data. CCAs underlie everyday activities such as web browsing and video streaming, and largely determine the performance and stability of the Internet~\cite{Reno}.
For a CCA, functional correctness alone is insufficient as its quality depends on how it behaves across the wide range of operating environments it may encounter; trusting an LLM-generated CCA therefore requires behavioral evidence across those operating environments.

We treat each generated CCA implementation as a candidate. Evaluating these candidates' behaviors requires executing them across different operating environments and observing their resulting performance.
These tasks are expensive, specifically:
1) since the generated CCAs have not yet been fully validated and operate as kernel components, each evaluation must run in an isolated kernel environment, increasing the cost of execution;
2) behavioral evaluation must cover the operating environments that a CCA may encounter. In our setting, combinations of various network parameters yield over a thousand operating environments;
3) each run lasts tens of seconds to observe stable network behavior and is repeated for stable results.
Together, these factors make exhaustive behavioral evaluation of dozens of generated CCAs cost on the order of thousands of machine-hours, while generation takes only minutes, making behavioral evaluation a bottleneck for building trust in LLM-driven CCA design.

Closing this gap requires an evaluator to use substantially fewer measurements while preserving the behavioral evidence provided by full evaluation.
Specifically, for each candidate, the evaluation should preserve its performance across operating environments, revealing where its behavior performs well or degrades;
across candidates, it should also preserve the ranking produced by full evaluation, supporting reliable comparison and selection. We therefore consider three goals for behavioral evaluation:
(1) \textit{Scalability}: evaluation should require substantially fewer measurements, so that behavioral evaluation can keep pace with generation phase;
(2) \textit{Profile Fidelity}: evaluation should faithfully reconstruct each candidate's performance across operating environments, preserving where its behavior performs well or degrades;
and (3) \textit{Ranking Fidelity}: evaluation should preserve the candidate ranking produced by full evaluation, so that candidate comparison and selection retain the same ordering.

Simply reducing measurements can compromise Profile Fidelity and Ranking Fidelity: testing fewer operating environments or skipping candidates leaves gaps that must be reconstructed, and predicting unmeasured results without checking whether the supporting evidence applies can lead to inaccurate profiles and rankings.
Therefore, our central question is: how can we minimize candidate-environment measurements while preserving Profile Fidelity and Ranking Fidelity?

We use a fully measured characterization dataset and observe that candidates within a pool exhibit substantial shared behavioral structure across operating environments, which we call \textit{family resemblance}.
Candidates in the same pool typically originate from a common base implementation, are generated toward the same optimization objective, and are evaluated over a common set of operating environments.
At the same time, candidates retain candidate-specific differences in how they respond across environments.
This leads to our key insight: evaluation can reuse existing evidence for shared behavior and concentrate measurements on the candidate-specific differences that must be preserved.

Building on this insight, we propose EvalTransfer.
EvalTransfer uses a small set of common probe measurements to select a source candidate and fully measures its performance across all operating environments, while measuring the remaining candidates only in a small subset of environments.
The fully measured source provides evidence for behavior shared across candidates, while each target's probe measurements capture its candidate-specific differences.
It uses a simple scalar mapping to reuse the measured source profile for behavior shared with each target, and predicts the remaining candidate-specific differences from the target's probe measurements.
Probe selection covers the operating-environment space while exposing candidate-specific variation and maintaining a representative sample distribution.
The resulting performance profiles retain which values are measured and which are estimated.

Family resemblance is a pool-level tendency that may not hold for every source--target pair.
EvalTransfer therefore uses target probes to assess whether source evidence is suitable for each target.
When the source evidence is unsuitable, it falls back to reconstruction based only on the target's own measurements.

We evaluate EvalTransfer on 294 LLM-generated CCA candidates spanning five LLM families, different base algorithms, and generation objectives.
We build a fully measured evaluation database across all 294 candidates and all environments, which cost 952,560 network emulation runs, totaling approximately 7,938 machine-hours.
In our evaluation, under the same measurement budget, EvalTransfer achieves both higher Profile Fidelity and higher Ranking Fidelity than prior methods.
The evidence reuse substantially reduces the measurement cost: across the five datasets, EvalTransfer reduces emulation cost by 37--55\% relative to the best prior method to reach same Ranking Fidelity goal and by 50--80\% to reach same Profile Fidelity goal.

This paper makes three main contributions.
\begin{enumerate}
    \item \textbf{Formulating pool evaluation and characterizing shared structure.}
    We formulate candidate-pool evaluation under a limited measurement budget, targeting scalability subject to Profile Fidelity and Ranking Fidelity requirements.
    This formulation exposes an opportunity for cross-candidate evidence reuse, where existing evidence can account for shared behavior, allowing new measurements to focus on candidate-specific differences.
    \item \textbf{Reducing evaluation cost through evidence reuse.}
    We propose EvalTransfer, which reduces evaluation cost by reusing evidence for shared behavior and concentrating target measurements on candidate-specific differences.
    \item \textbf{Evaluating scalability and the two fidelities.}
    We construct fully measured datasets from large scale network emulation runs covering LLM-generated CCA candidates across five LLM families.
    We evaluate EvalTransfer on these datasets and show that it achieves all three evaluation goals while outperforming prior methods.
\end{enumerate}

\section{Background and motivation}\label{sec:problem}

\subsection{Congestion Control background}

Congestion Control Algorithms are an essential component of network transport.
They operate on virtually every Internet host, controlling sending rates and collectively determining how finite network resources are shared.
Designing a CCA is basically about trade-offs among setting different design objectives and using different network signals.
Recent work has begun leveraging the understanding and generation capabilities of LLMs to optimize general-purpose objectives CCAs and to design customized CCAs for specific scenarios.
Since a CCA can affect traffic beyond the local host on which it is deployed, its evaluation needs to cover the broad range of operating environments it may encounter.
Following the dimensions defined in the RFC~\cite{rfc9743}, our evaluation setting involves diverse operating-environment parameters, including capacity (bandwidth), delay, loss rate, buffer size, and the number of concurrent link flows.

\subsection{Evaluation background}\label{sec:evaluationbackground}
In a general LLM-driven generate-evaluate-select loop, the evaluator collects environment-level behavioral evidence for each candidate and derives candidate-level scores and rankings used by selection and the next round.
We formulate this evaluator's task as reconstructing performance profiles from behavioral evidence under a measurement budget, without assuming a particular outer-loop selection policy.
Each round produces a candidate pool
$\mathcal{C}=\{c_1,\ldots,c_M\}$, which is evaluated over a common set of
$N$ operating environments
$\mathcal{E}=\{e_1,\ldots,e_N\}$.

For a scalar performance metric, let
$P_{ij}:=P(c_i,e_j)$ denote the performance of candidate $c_i$
under operating environment $e_j$, obtained through execution-based evaluation.
In CCA study, these measurements are obtained through network emulation for metrics including throughput, aggregate utility, queueing delay, retransmission ratio, and fairness~\cite{rfc9743}.
Exhaustively evaluating every candidate-environment pair yields the performance matrix, which organizes measured behavioral evidence along the candidate and operating-environment axes,
\[
\mathbf{P}
=
\begin{bmatrix}
P_{11} & \cdots & P_{1N}\\
\vdots & \ddots & \vdots\\
P_{M1} & \cdots & P_{MN}
\end{bmatrix}
\in\mathbb{R}^{M\times N}.
\]
The $i$-th row
$\mathbf{p}_i=[P_{i1},\ldots,P_{iN}]$
is the environment-level performance profile of candidate $c_i$ and
represents its behavioral evidence across all environments,
while the $j$-th column contains the performance of all candidates in
environment $e_j$.
For candidate ranking, we compute each row's mean performance
\(
    s_i=\frac{1}{N}\sum_{j=1}^{N}P_{ij},
\)
and define the aggregate performance-score vector as
\(
    \mathbf{s}=[s_1,\ldots,s_M].
\)
Measurement cost counts observed matrix entries; reducing it means observing only a subset of $\mathbf{P}$.

\subsection{Budgeted evaluators}\label{sec:budgeted}

Given the three goals for trustworthy behavioral evaluation, the evaluation objective is to minimize the number of measurements while preserving Profile Fidelity and Ranking Fidelity.
Given fidelity-loss targets $\varepsilon_{\mathrm{prof}}$ and $\varepsilon_{\mathrm{rank}}$, we formulate this objective as
\begingroup
\setlength{\abovedisplayskip}{3pt}
\setlength{\belowdisplayskip}{3pt}
\setlength{\abovedisplayshortskip}{3pt}
\setlength{\belowdisplayshortskip}{3pt}
\[
    \begin{aligned}
    & \min_{\pi,\mathcal{A}} |\Omega| \\[-2pt]
    \text{s.t.}\quad
    & \mathcal{L}_{\mathrm{prof}} \leq \varepsilon_{\mathrm{prof}}, \qquad
      \mathcal{L}_{\mathrm{rank}} \leq \varepsilon_{\mathrm{rank}} ,
    \end{aligned}
\]
\endgroup
where $\pi$ selects the measured candidate--environment pairs $\Omega$, and $\mathcal A$ reconstructs the remaining entries to produce $\widehat{\mathbf P}$.
Thus, $|\Omega|$ represents evaluation cost, while the two constraints specify the required Profile Fidelity and Ranking Fidelity.

\textbf{Profile Fidelity.}
The reconstructed matrix should preserve each candidate's performance profile across operating environments.
We measure reconstruction loss using matrix-level mean absolute error:
\(
    \mathcal{L}_{\mathrm{prof}}
    (\mathbf{P},\widehat{\mathbf{P}})
    =
    \frac{1}{MN}
    \sum_{i=1}^{M}
    \sum_{j=1}^{N}
    \left|P_{ij}-\widehat{P}_{ij}\right|.
\)

\textbf{Ranking Fidelity.}
The reconstructed matrix should preserve the candidate ranking obtained from exhaustive evaluation using the chosen evaluation score.
Let
\(
    \widehat{s}_i=\frac{1}{N}\sum_{j=1}^{N}\widehat{P}_{ij},
    \widehat{\mathbf{s}}=[\widehat{s}_1,\ldots,\widehat{s}_M].
\)
We define ranking loss using Kendall's $\tau_b$:
\(
    \mathcal{L}_{\mathrm{rank}}
    (\mathbf{P},\widehat{\mathbf{P}})
    =
    1-\tau_b(\mathbf{s},\widehat{\mathbf{s}}),
\)
where $\mathcal{L}_{\mathrm{rank}}=0$ indicates perfect agreement with the full-evaluation ranking.

\subsection{Limitations of existing axis-wise reduction methods}
\label{sec:existing-limit}

\textbf{Row-wise reduction.}
Mahak~\cite{Mahak_ICNP25} samples environments separately for each candidate and fits an independent regressor for each row $\mathbf{p}_i$.
This design supports Profile Fidelity goal, where each row is estimated independently.

\textbf{Column-wise reduction.}
He et al.~\cite{he2025congestion_arxiv} select a shared subset of informative columns, measure these environments across candidates, and use the results to estimate candidate-level aggregate scores.
This design supports only Ranking Fidelity goal, and does not produce Profile Fidelity estimate.

\subsection{Cross-candidate evidence reuse}

The two approaches above reduce measurements either independently within individual rows or through a shared subset of columns.
Based on the family resemblance observation, we argue that measurements from one candidate may provide evidence for behavior shared with another candidate, and therefore the limited budget can be used to focus on candidate-specific differences.
We next examine whether LLM-generated CCA pools exhibit such shared structure and how it can support evidence reuse.

\begin{figure}
    \centering
    \includegraphics[width=0.43\linewidth]{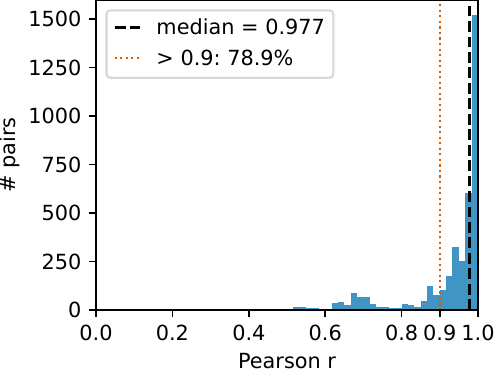}
    \hfill
    \includegraphics[width=0.43\linewidth]
    {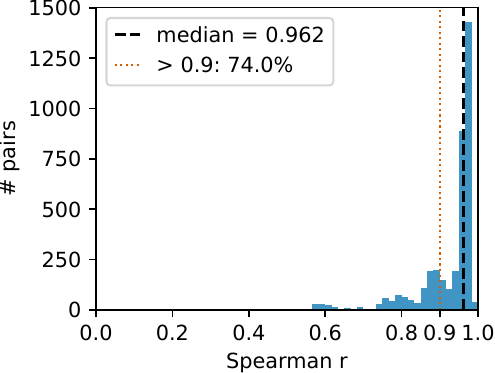}
    \caption{Pairwise Pearson and Spearman correlations between candidate performance profiles. High correlations indicate family resemblance across most pairs, while lower-tail pairs remain behaviorally distinct.}
    \label{fig:PerformanceSimilarity}
\end{figure}
\section{Behavioral evidence transfer model and analysis}\label{sec:transferabilityAnalysis}

This section formalizes the decomposition underlying cross candidate evidence reuse and characterizes when source evidence is suitable for transfer.

\subsection{Shared behavioral structure in CCA pools}\label{sec:TransferabilityPool}

\textit{1) Characterization pool.}\label{sec:poolgen}
We repeatedly prompt multiple LLMs at high sampling temperature using the same template. Each prompt provides a Linux Reno congestion control implementation as the reference and requires explicit modifications~\cite{he2025congestion_arxiv,Zhang_2025_towardsnonexpertccc}.
This process produces 67 candidates. We fully evaluate each candidate across 1,080 operating environments spanning bandwidth, delay, loss rate, buffer size, and number of concurrent flows, and construct its complete throughput performance profile. Section~\ref{sec:evaluation}
subsequently examines this structure across additional CCAs, prompts, metrics, and LLM generators.

\textit{2) Family resemblance across candidate performance profiles.}\label{sec:new_mixed_similarity}
We examine pairwise Pearson and Spearman correlations \footnote{Pearson/Spearman measures strength and direction of a linear relationship/monotonic association.
Their value range in [-1, 1]. Value of 1 means a positive and linear/monotonic relationship.
}
between candidate performance profiles. Fig.~\ref{fig:PerformanceSimilarity} shows median correlations of 0.977 and 0.962, respectively;
78.9\% of candidate pairs have Pearson correlation above 0.9, and 74.0\% have Spearman correlation above 0.9.
Strong cross-candidate association appears across most of the pool.
The high Pearson correlations motivate testing scalar rescaling.
The lower tails of both distributions reveal a smaller subset of behaviorally distinct pairs for which shared source evidence may be less suitable, motivating transfer-suitability checking.

\subsection{Linear shared component and target-specific residual}\label{sec:shared_component}

Let $S$ be a fully evaluated source candidate and $T$ a target candidate.
Let $\mathbf{S}, \mathbf{T} \in \mathbb{R}^{N}$ also denote their
performance profiles (rows of $\mathbf{P}$) over the same $N$ environments, where $S(e)$ and $T(e)$ denote their measured performance in environment $e$.
For this characterization, both profiles are fully measured.
The observed approximate linear relationship is $\mathbf{T}\approx w_{S,T}\mathbf{S}$, with the exact decomposition:
\begin{equation}
    \mathbf{T}
    =
    w_{S,T}\mathbf{S}
    +
    \mathbf{r}_{S,T}.
\end{equation}
$w_{S,T}\mathbf{S}$ captures the source-derived shared component and $\mathbf{r}_{S,T}$ the remaining non-linear target-specific variation.

For each ordered source--target pair, we fit a full-profile characterization coefficient from the fully measured profiles:
\(
    w_{S,T}
    =
    \mathrm{Cov}(\mathbf{S},\mathbf{T})/\mathrm{Var}(\mathbf{S}),
\)
where $\mathrm{Cov}$ and $\mathrm{Var}$ denote covariance and variance computed across the common operating environments in these full profiles. Any constant offset is carried by the residual
\(
    \mathbf{r}_{S,T} = \mathbf{T} - w_{S,T}\mathbf{S}.
\)

\begin{figure}
    \centering
    \subfloat[A pair with median \(\alpha\).\label{fig:transfer_decomposition}]{
        \begin{minipage}{0.23\textwidth}
        \centering
        \includegraphics[width=\linewidth]{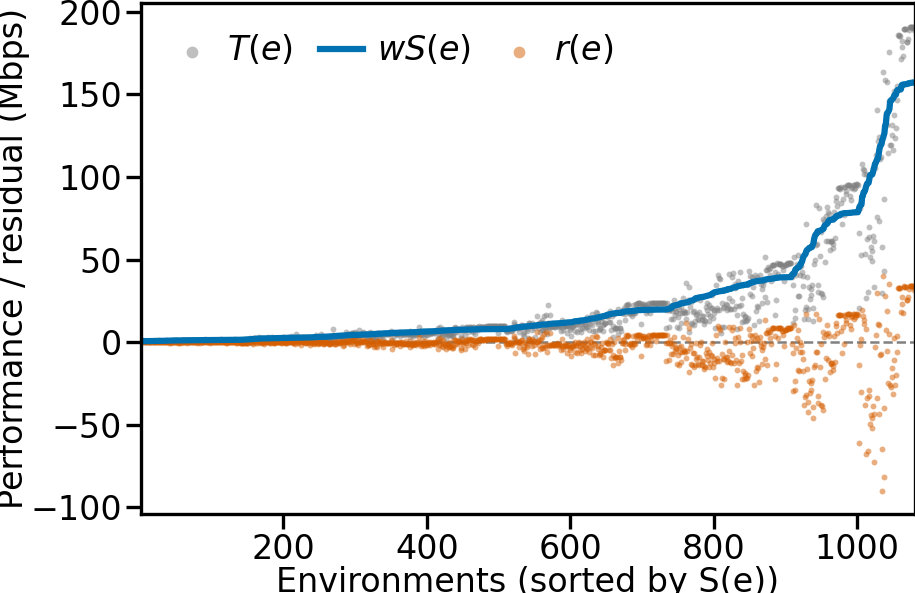}
        \end{minipage}
    }
    \hfill
    \subfloat[A pair with relatively large \(\alpha\).\label{fig:variance_ratio}]{
        \begin{minipage}{0.23\textwidth}
        \centering
        \includegraphics[width=\linewidth]{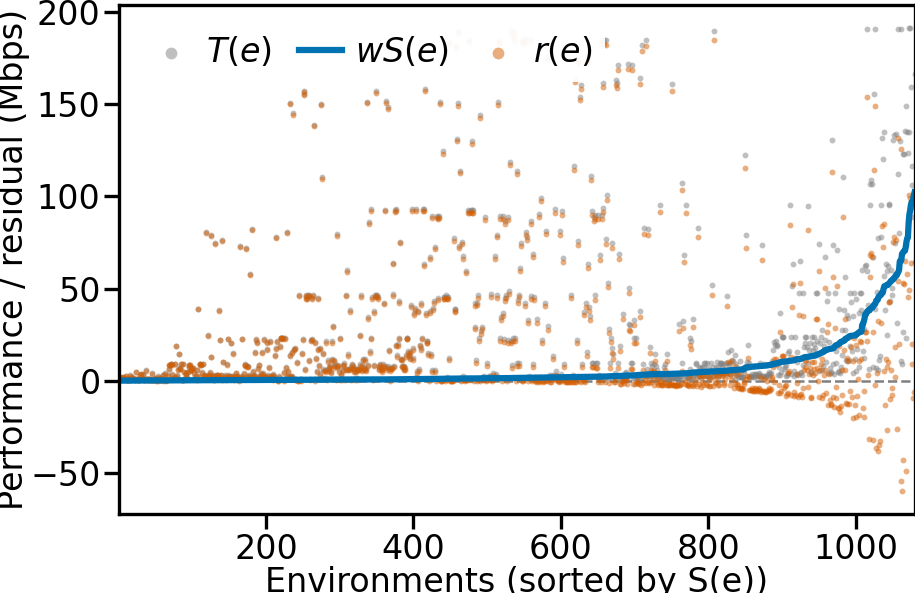}
        \end{minipage}
    }
    \caption{Example source--target decompositions. Environments are sorted by source performance \(S(e)\). The scaled source \(wS(e)\) captures shared variation, while the residual \(r(e)\) captures target-specific variation.}
    \label{fig:transfer_variance}
\end{figure}

\begin{figure}
    \centering
        \includegraphics[width=0.95\linewidth]{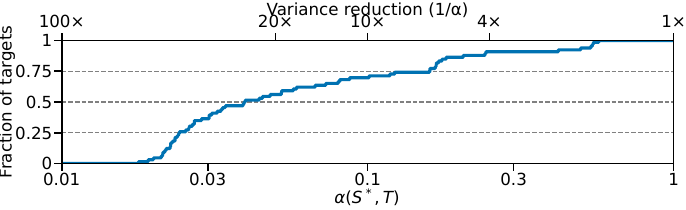}
        \caption{Variance ratio \(\alpha(S^{*},T)\) across targets, where \(S^{*}\) minimizes the full-profile ratio for each target. Smaller \(\alpha\) indicates less target-specific variation after source reuse; the upper axis shows times of variance reduction \(1/\alpha\).}
        \label{fig:varianceratio}
\end{figure}

\subsection{Variance ratio and transfer suitability}\label{sec:Transferability}

Reusing the source profile can be beneficial when the remaining target-specific variation is smaller than the variation that would otherwise need to be inferred from the target alone. Following established variance-reduction principles~\cite{glasserman2003monte,peherstorfer2018survey}, we quantify this benefit by the fraction of target variation remaining after source-evidence reuse.

We define the transferability variance ratio as
\begin{equation}
    \alpha(S,T)
    =
    \frac{
        \operatorname{Var}(\mathbf{T} - w_{S,T}\mathbf{S})
    }{
        \operatorname{Var}(\mathbf{T})
    },
    \operatorname{Var}(\mathbf{T}) \neq 0.
\end{equation}

Smaller $\alpha(S,T)$ means less target-specific variation remains after source-evidence reuse. A value $\alpha(S,T)$ below one indicates that reusing the scaled source profile reduces the remaining target-specific variation, making the source evidence suitable under this variance criterion. A value at or above one indicates no reduction under this criterion.

Fig.~\ref{fig:transfer_variance} illustrates the decomposition for a source-target pair.
The blue line is the scaled source profile, which represents the shared behavior; the yellow and gray dots represent the residual and target profiles across environments, respectively.
Fig.~\ref{fig:transfer_decomposition} shows the median $\alpha$ scenario, where the blue lines make the yellow dots' distribution have less variance.
Fig.~\ref{fig:variance_ratio} shows the relatively large $\alpha$ scenario, where the yellow dots are spread across the space, with larger variance.
Fig.~\ref{fig:varianceratio} is the CDF of remaining variation when each target is paired with the source that minimizes $\alpha$ using the fully measured profiles.
The distribution shows that many targets have a source that can account for most of their environment-dependent variation, establishing the potential benefit of source-evidence reuse.

\section{Design Challenges}\label{sec:challenges}

The analysis in \S\ref{sec:transferabilityAnalysis} shows that candidates in the same pool often exhibit reusable shared behavioral structure: a source profile can account for much of a target's behavior across environments, leaving a smaller target-specific residual.
However, this analysis is based on fully measured performance profiles.
In practical evaluation, these complete profiles are unavailable when measurement decisions must be made, and obtaining them for every candidate would eliminate the intended cost reduction.
Operationalizing cross-candidate evidence reuse under a limited measurement budget therefore raises three challenges.

\textbf{Challenge 1: Selecting reusable source evidence from partial observations.}
A useful source should capture the shared behavior in the candidate pool and leave relatively little target-specific variation for each target candidate in reconstruction.
This creates a circular dependency problem in obtaining the source-target relationship.
That is, selecting a source requires knowledge of the source-target relationship, while accurately characterizing that relationship in turn requires the full performance profiles that the evaluator aims to avoid.

\textbf{Challenge 2: Allocating limited target measurements to candidate-specific differences.}
Once source evidence for shared behavior is selected, the remaining measurement budget should characterize the target-specific variation that distinguishes each candidate.
However, the locations of residual differences are unknown before target measurements are collected.
At the same time, the probe set must provide sufficient environment-space coverage and support stable scaling estimates. To support the Ranking Fidelity goal, it should also support candidate-level comparison.
These requirements place competing demands on the same limited probe budget.

\textbf{Challenge 3: Determining source suitability from limited target evidence.}
The observed family resemblance does not imply that every source provides suitable evidence for every target.
\S\ref{sec:Transferability} characterizes source suitability using the remaining target-specific variation relative to the target's full profile, but that full profile is unavailable during budgeted evaluation.
The evaluator must therefore determine from limited target probes whether source evidence sufficiently reduces the variation that still needs to be reconstructed, and route unsuitable targets to target-only prediction.

\section{EvalTransfer Design}\label{sec:modelOverview}
\label{sec:Similar}

Challenges in \S\ref{sec:challenges} state the gap between the evidence reuse opportunity identified and a practical budgeted evaluator.
EvalTransfer addresses the challenges at runtime above through a stepped evaluation workflow that progressively determines what evidence can be reused and where new measurements are needed.
 (1) \textbf{Shared environment probing.} It evaluates all candidates in a small shared set of operating environments chosen for coverage, obtaining partial performance profiles.
 (2) \textbf{Source selection, evaluation, and target assignment.} Using these partial profiles, PPC selects source candidate(s) and assigns the remaining candidates as targets. EvalTransfer fully evaluates the selected sources across all operating environments to obtain reusable evidence for shared behavior.
 (3) \textbf{Target environment probing.} For targets assigned to the same source, residual-aware probing directs measurements toward candidate-specific differences, followed by distribution-matching probing to improve the representativeness of the probe set.
 (4) \textbf{Suitability check and profile reconstruction.} EvalTransfer uses the target probes to assess source suitability. Suitable targets are reconstructed by combining the measured source profile with estimated target-specific residuals; unsuitable targets use target-only independent prediction.

\begin{figure}[t]
    \centering
    \includegraphics[width=0.9\linewidth]{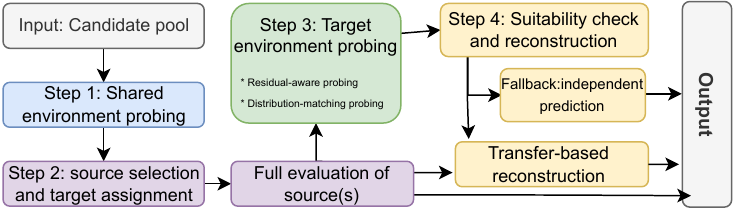}
    \caption{EvalTransfer's workflow. Step~1: Shared environment probing; Step~2: Source selection, Source evaluation, and target assignment; Step~3: Target environment probing, including residual-aware and distribution-matching probing;
    Step~4: Suitability check and profile reconstruction.}
    \label{fig:Overview}
\end{figure}

\subsection{Step 1: Shared environment probing}
\label{sec:sampling}

We first select environments that span the range of network
parameters.
The first probe is the feasible environment closest to the centroid of the environment feature space.
Each subsequent probe is the environment farthest from those already selected.
We adopt this greedy farthest-point strategy from~\cite{Mahak_ICNP25,wu2019active}; it provides broad coverage of bandwidth, round-trip time, loss, buffer size, and competing-flow count.

All candidates are evaluated in these shared environments, providing the partial performance profiles.

\subsection{Step 2: Source selection, evaluation, and target assignment}
\label{sec:source_selection}
\label{sec:source_selection_optimal}

To enable runtime source selection from partial performance profiles measurements, we first characterize the ideal source-selection objective when full performance profiles are available.
Using the measurement transfer decomposition for evidence reuse requires one or more fully evaluated source performance profiles.
After scalar rescaling, we define the transfer distance from source $S$ to target $T$ as
\(
     d(S,T)
    =
    \min_{w}
    \frac{
        \operatorname{Var}
        \left(
            \mathbf{T}-w\mathbf{S}
        \right)
    }{
        \operatorname{Var}(\mathbf{T})
    },
    \operatorname{Var}(\mathbf{T})\neq 0.
\)
This quantity is the minimum transferability variance ratio achievable by scalar rescaling from $S$ to $T$.
A desirable source therefore has a small transfer distance to many targets in the candidate pool.
If all pairwise transfer distances were known, the optimal source set under a budget of \(m\) fully evaluated sources would be
\(
    A^{*}
    =
    \arg\min_{A\subseteq \mathcal{C},\ |A|=m}
    \sum_{T\in \mathcal{C}}
    \min_{S\in A}
    d(S,T).
    \label{eq:multi_source_objective}
\)
These assignments therefore form a k-medoids-style selection and assignment objective that selects $m$ candidate medoids and minimizes the total transfer distance from each target to its assigned source.
Minimizing this objective favors sources that account for more of the target's shared behavior, leaving less target-specific variation to estimate from limited target measurements.

To address Challenge~1 at runtime, we design Partial Performance Centered (PPC) source selection method to approximate the objective.
PPC approximates the full-profile $k$-medoids objective using the step~1 partial profiles.
It computes a partial-profile distance, selects the source set, and assigns each target to the selected source with the smallest partial-profile distance.
PPC introduces no additional measurement cost, as the step~1 probes are already required for every candidate to fit the transfer factor and residual predictor, and PPC reuses these mandatory observations for source selection.

After selecting and fully evaluating a source, EvalTransfer fits an initial scaling factor $\widehat{w}$ for each assigned target from the shared probes.
For each observed target probe $e_k$, it computes the residual observation
\(r(e_k)=T(e_k)-\widehat{w}S(e_k)\).
A random-forest regressor trained on these residual observations and environment features predicts $\widehat{r}(e)$ for unmeasured environments.

\subsection{Step 3: Target environment probing}

\subsubsection{Residual-aware probing}

Step~1 provides broad environment-space coverage but may miss localized areas with large target-specific residuals.
step~3 aims to select probes in residual space.
Using the current $\widehat{w}$, EvalTransfer updates the residual observations and refits the residual predictor.
For each unevaluated environment, EvalTransfer forms a joint vector
of predicted residuals across the targets assigned to the same source.
It then selects the environment whose predicted residual vector is
farthest from those of the environments already observed.
After each selection, EvalTransfer evaluates the targets in the new
environment, retrains their residual predictors, and recomputes the
predicted residuals of the remaining environments.
This sequential update directs subsequent probes toward residual
structure not yet represented in the probe set.

\textbf{Shared target probe set.}
All targets assigned to a source $S$ use the same $K$ probe environments, denoted by $O\subseteq\mathcal{E}$ with $|O|=K$.
This avoids differences caused solely by evaluating candidates in different environments and supports consistent aggregate comparisons and rankings.

\subsubsection{Distribution-matching probing}
\label{sec:scaling}

Residual-aware probing emphasize coverage in environment and residual spaces, which can make the resulting probe distribution unrepresentative of the full environment set.
This distribution mismatch can destabilize the fitted scaling factor and candidate-level aggregate scores used for ranking.

For each unevaluated environment, EvalTransfer computes the energy distance~\cite{SZEKELY20131249} between the full environment feature distribution and the probe environment-feature distribution.
It greedily selects the environment that reduces the energy distance the most, making the final probe set increasingly representative of the full environment distribution.
The resulting probe set supports unbiased scaling-factor fitting.

Unlike the full-profile characterization coefficient $w_{S,T}$ in \S\ref{sec:shared_component}, $\widehat{w}$ is the runtime probe-based estimate used when complete target profiles are unavailable.
We estimate the factor as
\[
    \widehat{w} = \operatorname{median}_{e \in O}\,  T(e)/S(e),
\]
and recompute $\widehat{w}$ whenever residual-aware probing adds new observations.
A runtime least-squares fit would be dragged by the high-residual environments that residual-aware probing deliberately oversamples.
This median-of-ratios estimate is robust to this contamination, and any constant offset or residual slope suboptimality is absorbed by the residual predictor $\widehat{r}$.

\subsection{Step 4: Suitability check and profile reconstruction}
\label{sec:prediction}
\label{sec:failure_detection}

Section~\ref{sec:new_mixed_similarity} shows that family resemblance does not hold equally across all candidate pairs: some source--target pairs are unsuitable for transfer.
EvalTransfer must identify such pairs from only the $K$ probe measurements and switch to target-only independent prediction when source evidence is unsuitable for reconstructing the target profile.

\textbf{Transfer suitability detection.} After evaluating $T$ in the probe set $O$, EvalTransfer
computes
\(
\widehat{\alpha}(S,T)=\mathrm{Var}_{e\in O}[T(e)-\widehat{w}S(e)]/\allowbreak\mathrm{Var}_{e\in O}[T(e)]
\)
at the median-of-ratios $\widehat{w}$ of \S\ref{sec:scaling}. Because $\widehat{w}$ is not the in-sample variance-minimizing fit (which would cap the ratio at one and make the test degenerate), $\widehat{\alpha}$ may exceed one; EvalTransfer falls back when $\widehat{\alpha}\ge 1$, the break-even point identified in \S\ref{sec:Transferability}.

\textbf{Transfer-based reconstruction.}
For a suitable source--target pair and an unobserved environment, EvalTransfer reconstructs the target's performance profile by
\(
    \widehat{T}(e)=\widehat{w}S(e)+\widehat{r}(e)
\)

\textbf{Fallback.}
For a flagged pair, EvalTransfer trains an independent performance predictor of $T(e)$ from the environment features without using $S(e)$.
This follows the same independent per-candidate prediction strategy used by Mahak~\cite{Mahak_ICNP25}.

\textbf{Prediction model.}
For transfer-suitable targets, the residual predictor estimates the candidate-specific residual \(\widehat{r}(e)\) in unmeasured environments, which is combined with the scaled source profile to reconstruct \(\widehat{T}(e)\). For fallback targets, the independent predictor directly estimates \(\widehat{T}(e)\) from the target's own measurements. Both use min-max-normalized environment features as input.
We use random-forest regressor for both predictors because: the available training set is small and non-uniformly sampled because residual-aware probing oversamples areas with candidate-specific differences; the residual function can contain localized rather than globally smooth structure; and Step~3 repeatedly retrains the predictor, so fitting time should be negligible relative to an emulation run.

\section{Implementation}\label{sec:Implementation}

EvalTransfer is implemented in Python. The controller performs source selection and sequential probe selection, requests candidate-environment measurements through Mininet~\cite{lantz2010network}, and trains the residual or independent predictors from the measurements collected so far.
The generated CCA candidates are actual congestion control implementations executed in the real Linux kernel network stack, providing execution-based behavioral evidence.

\textbf{Prompt design.}
We design the following evolution goal and corresponding prompts:
\textbf{P1 (qualitative multi-objective):} Natural-language description targeting throughput while penalizing queue buildup, oscillation, retransmissions, and unfairness\cite{he2025congestion_arxiv}.
\textbf{P2 (weighted utility):} Same goal as P1, while adding an explicit five-term utility function with fixed weights.
\textbf{P3 (throughput-delay tradeoff):} a simplified variant of P2 with a two-term utility over throughput and RTT.

\textbf{Datasets.}
To verify its generality, we extend the workflow (\S\ref{sec:poolgen}) across famous established congestion control families: Reno\cite{Reno}, CUBIC\cite{ha2008cubic}, and BBR\cite{cardwell2016bbr}; three prompt-design styles; and five LLM families.
We use five pools with a total of 294 candidates: Reno uses P1, P2, and P3, while CUBIC and BBR each use P1 only.
Each candidate-environment pair is emulated three times for 30~seconds per run, with load validation via link calibration checks.

\section{Evaluation}\label{sec:evaluation}

We evaluate scalability through measurement cost, Profile Fidelity through $\mathcal{L}_{\mathrm{prof}}$, and Ranking Fidelity through $\mathcal{L}_{\mathrm{rank}}$ (\S\ref{sec:budgeted}).
We structure our evaluation around the following research questions:
\textbf{RQ1: Scalability and fidelity.}
How much can EvalTransfer reduce measurement cost while maintaining Profile Fidelity and Ranking Fidelity, and how do the two fidelities compare at equal budgets?
\textbf{RQ2: Mechanism Analysis.}
How do shared evidence reuse, residual prediction of candidate-specific differences from target probes, and source selection contribute to EvalTransfer's performance?
\textbf{RQ3: Boundary, Sensitivity, and Generality.}
How sensitive is EvalTransfer to the number of source candidates, when is source evidence unsuitable for transfer and fallback triggered, and how broadly does family resemblance hold?

\subsection{Experimental setup}\label{sec:eval:setup}

\textbf{Measurement budget.}
Using the same notation as in \S\ref{sec:evaluationbackground}, we define the budget ratio relative to exhaustive evaluation as $B=|\Omega|/(MN)$, where $M$ is the number of candidates and $N$ is the number of operating environments.
For example, a 10\% budget allows measurements equivalent to 10\% of all candidate-environment pairs in exhaustive evaluation.
EvalTransfer's budget includes the complete evaluation of its selected source candidate(s).

\textbf{Environment space.}
Each candidate CCA is evaluated across a 1{,}080-environment grid defined by the five parameters and ranges shown in Table~\ref{tab:Netowkeparamtable}.

\begin{table}
\centering
\footnotesize
\caption{Operating environment parameters and their ranges.}
\begin{tabular}{l l l}
\hline
Notation & Parameter & Range \\
\hline
bw &
bandwidth &
1-500Mbps\\

RTT &
Round-trip time (RTT)&
1-500ms\\

loss &
Loss rate &
$\{0\%, 0.01\%, 0.1\%, 1\%\}$ \\

flow &
\shortstack[l]{Concurrent flows sharing\\the bottleneck} &
$\{1, 2, 8\}$\\

buffer &
\shortstack[l]{Buffer size ($\times$ bandwidth-\\delay product)} &
$\{0.5, 1, 2\}$\\

\hline
    \end{tabular}

    \label{tab:Netowkeparamtable}
\end{table}

\begin{figure*}
    \centering
    \subfloat[Profile Fidelity (MAE). Lower is better.\label{fig:eval:subfig_mae}]{
        \begin{minipage}{0.45\linewidth}
        \centering
        \includegraphics[width=\linewidth]{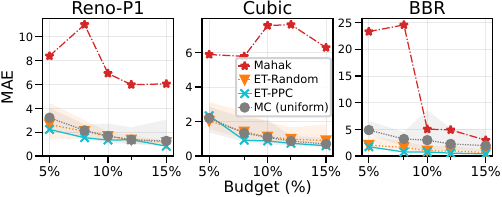}
        \end{minipage}
    }
    \hfill
    \subfloat[Ranking Fidelity (Kendall's $\tau_b$). Higher is better.\label{fig:eval:subfig_tau}]{
        \begin{minipage}{0.45\linewidth}
        \centering
        \includegraphics[width=\linewidth]{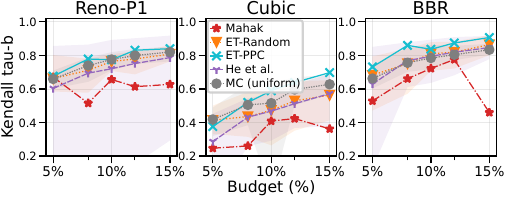}
        \end{minipage}
    }
    \caption{Profile Fidelity (a) and Ranking Fidelity (b) versus measurement budget. MC: uniform $\Omega$, ALS $r=2$. Shade: mean $\pm$ std.
    }
    \label{fig:combined_figure}
\end{figure*}

\textbf{Baselines.}
We compare the following methods:
\textit{Ground Truth} evaluates every candidate across all 1,080 environments.
\textit{He et al.}~\cite{he2025congestion_arxiv} selects informative environment subsets to produce a candidate ranking; we reproduce this ranking method and compare it only in ranking evaluation.
\textit{Mahak}~\cite{Mahak_ICNP25} builds an independent per-candidate performance profile via active learning.
Matrix completion (MC)~\cite{CandesRecht2009} provides a generic low-rank baseline for exploiting cross-candidate structure: \textit{MC (ET $\Omega$)} factorizes exactly the entries ET-PPC observes, and \textit{MC (uniform)} draws a uniformly random observation set of identical size.
We use alternating least squares (ALS) matrix completion with fixed rank \(r=2\) across all datasets, the best single configuration across datasets.

We abbreviate EvalTransfer as ET. We report two variants: \textit{ET-PPC} and the random source baseline \textit{ET-Random}. This isolates the contribution of source selection from the transfer mechanism.

\textbf{Metrics.}
We measure three quantities:
(1)~\textit{Profile Fidelity}: $\mathcal{L}_{\mathrm{prof}}$, the mean absolute error (MAE) between predicted and true throughput across all (candidate, environment) pairs.
(2)~\textit{Ranking Fidelity}: $\mathcal{L}_{\mathrm{rank}}=1-\tau_b$, where Kendall's \(\tau_b\) measures agreement between the predicted and true rankings of candidates by their mean aggregate utility across environments.
(3)~\textit{Scalability}: evaluation cost, measured as cumulative emulation machine-time (emulation entries $\times$ single run duration), corresponding to $|\Omega|$ under the fixed execution setup.
Reconstruction uses throughput, whereas ranking uses mean aggregate utility; these are separate scalar-metric instances of the formulation in \S\ref{sec:budgeted}.

\textbf{Ground-truth repeatability.}
On all our datasets, the median per-(candidate,environment) inter-repetition throughput std across the three runs is 0.27--0.56\,Mbps, which induces a noise floor of only 0.059--0.145\,Mbps on mean throughput score.

\textbf{Method budget allocation.}
Each method receives the same method-level budget.
For EvalTransfer, the budget remaining after full source evaluation is divided among target probes.
For the split of the method-level budget:
EvalTransfer assigns 50\% of the target-probe budget to Step~1 and 25\% each to residual-aware and distribution-matching probing;
Mahak splits its budget 50/50 between input- and output-space diversity sampling.

\textbf{Budget Ratio.}
For the budget trend and 10\% summary, we evaluate each method under $\{5\%,8\%,10\%,12\%,15\%\}$ budgets.
For fixed fidelity targets, we extend the budget sweep to $40\%$ to test whether baselines reach ranking $\tau_b \ge 0.8$ or reconstruction MAE $\le 1$\,Mbps.

\textbf{Stochastic repeats.}
Stochastic methods, including ET-Random, He et al.~\cite{he2025congestion_arxiv} and MC (uniform), are repeated 15 times. We report the mean and standard deviation.

\textbf{Number of source candidates.}
Unless studied in \S\ref{sec:source_number}, EvalTransfer uses one source candidate.

\subsection{Scalability and fidelity}\label{sec:eval:efficiency}

\begin{table}[t]
\centering
\caption{Method comparison at 10\% budget.}
\label{tab:eval-compact-panels}

\scriptsize
\setlength{\tabcolsep}{3.2pt}
\renewcommand{\arraystretch}{0.92}
\resizebox{\linewidth}{!}{
\begin{tabular}{lcccccc}
\toprule
Method & P1 & P2 & P3 & CUBIC & BBR & Mean \\
\midrule
\multicolumn{7}{l}{\textbf{MAE (smaller is better)}} \\
ET-PPC & \textbf{1.343} & 1.566 & 1.709 & \textbf{0.875} & \textbf{0.773} & \textbf{1.253} \\
ET-Random & 1.667 & 2.422 & 1.669 & 1.119 & 0.981 & 1.572 \\
MC (ET $\Omega$) & 2.367 & 4.519 & \textbf{1.462} & 1.366 & 3.632 & 2.669 \\
MC (uniform) & 1.683 & \textbf{1.537} & 1.573 & 1.089 & 2.980 & 1.772 \\
Best prior & 6.929 & 6.547 & 6.146 & 7.561 & 5.043 & 6.445 \\
\midrule
\multicolumn{7}{l}{\textbf{Kendall $\tau_b$ (larger is better)}} \\
ET-PPC & 0.774 & \textbf{0.858} & \textbf{0.897} & \textbf{0.590} & 0.836 & \textbf{0.791} \\
ET-Random & 0.764 & 0.760 & 0.840 & 0.473 & 0.810 & 0.729 \\
MC (ET $\Omega$) & 0.677 & 0.300 & 0.847 & 0.537 & \textbf{0.858} & 0.644 \\
MC (uniform) & \textbf{0.776} & 0.832 & 0.851 & 0.516 & 0.785 & 0.752 \\
Best prior & 0.721$_{\text{H}}$ & 0.747$_{\text{M}}$ & 0.748$_{\text{M}}$ & 0.468$_{\text{H}}$ & 0.794$_{\text{H}}$ & 0.696 \\
\bottomrule
\end{tabular}
}

\scriptsize
ET: EvalTransfer. P1--P3: Reno-P1--P3. For MAE, Best prior is Mahak; for ranking, it is the better of He et al. and Mahak. Mean is the unweighted average across datasets.
\end{table}

\subsubsection{The two fidelities at equal budgets}\label{sec:eval:quality}

\textbf{Profile Fidelity.}
At 10\% budget (Table~\ref{tab:eval-compact-panels}, Fig.~\ref{fig:eval:subfig_mae}), ET-PPC's mean throughput MAE of 1.253 Mbps, is lower than ET-Random (1.572), MC (uniform) (1.772), MC on ET's $\Omega$ (2.669), and the best prior method (6.445); across individual datasets, ET-PPC reduces MAE by a factor of 3.6--8.6 relative to Mahak.
This result is consistent with the source row accounting for shared behavior while target probes focus on the remaining candidate-specific variation.
\textbf{Ranking Fidelity.}
ET-PPC also has the highest mean Ranking Fidelity at 10\% budget (Fig.~\ref{fig:eval:subfig_tau}): mean $\tau_b$ 0.791, versus 0.729 for ET-Random, 0.752 for MC (uniform), and 0.696 for the best prior method, reaching $\tau_b=0.897$ on Reno-P3 and $0.836$ on BBR.
CUBIC is the hardest pool for ranking across all methods; its candidates are nearly tied in aggregate score, making small score errors more likely to change their ordering. ET-PPC's 0.590 still leads all baselines.

\textbf{Comparison with matrix completion.}
The strong cross-candi-date correlation in \(\mathbf{P}\) also makes generic low-rank matrix completion a natural baseline for exploiting cross-candidate structure.
Across the evaluated budgets, ET-PPC achieves higher Ranking Fidelity than the MC baselines in 19 of 25 dataset--budget settings and lower reconstruction error on average.
MC on ET's observation pattern performs worse than MC with uniformly sampled entries, consistent with EvalTransfer's observation pattern being co-designed for its source--residual decomposition rather than generic matrix factorization.

\subsubsection{Joint fidelity and measurement cost.}

\begin{figure}[t]
\centering
\includegraphics[width=\linewidth]{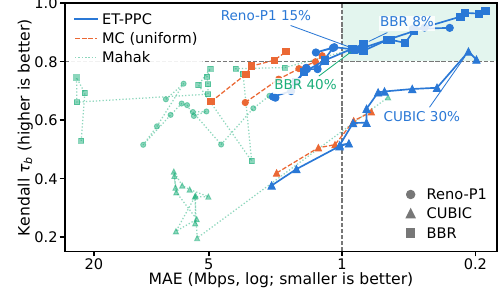}
\caption{Joint fidelity comparison.
Lines connect increasing budgets; the shaded region satisfies both fidelity requirements. He et al.~\cite{he2025congestion_arxiv} is omitted because it produces rankings only.}
\label{fig:joint-fidelity}
\end{figure}

Fig.~\ref{fig:joint-fidelity} compares Profile Fidelity and Ranking Fidelity across increasing measurement budgets for Reno-P1, CUBIC, and BBR; Reno-P2 and Reno-P3 show the same comparison and are omitted for space.
Labels mark the smallest tested measurement budget at which each method-dataset setting first satisfies both fidelity requirements.
The shaded upper-right region satisfies both requirements, MAE $\leq 1$\,Mbps and Kendall's $\tau_b \geq 0.8$. EvalTransfer reaches this region across the evaluated datasets, with the labeled points showing the required budgets for representative datasets.

We also compare the minimum budget required to reach each fidelity target separately.
Across the five datasets, EvalTransfer reduces the required budget by 37--55\% for Ranking Fidelity and 50--80\% for Profile Fidelity relative to the best prior method, and reaches every target with the smallest tested budget. The full per-dataset comparison is omitted for space.

\subsection{EvalTransfer Mechanism Analysis}\label{sec:eval:Ablation}

\begin{table}[t]
\centering
\scriptsize
\renewcommand{\arraystretch}{0.90}
\caption{Reno-P1 ablation.}
\label{tab:reno-p1-ablation}
\resizebox{\linewidth}{!}{
\begin{tabular}{lccc}
\toprule
Method & 5\% budget & 10\% budget & 15\% budget \\
\midrule
\multicolumn{4}{l}{\textbf{Panel A: Ablation stack} (each cell is Kendall $\tau_b$ / MAE)} \\
L1: & 0.761 / 5.634 & 0.802 / 8.501 & 0.809 / 8.913 \\
L2:  & 0.827 / 1.321 & 0.825 / 1.626 & 0.846 / 1.260 \\
L3:  & 0.671 / 8.385 & 0.656 / 6.929 & 0.627 / 6.054 \\
\midrule
\multicolumn{4}{l}{\textbf{Panel B: Source selection and aggregation} (Kendall $\tau_b$ / MAE)} \\
ET-Random & 0.662 / 2.648 & 0.764 / 1.667 & 0.808 / 1.151 \\
ET-PPC & 0.676 / 2.234 & 0.774 / 1.343 & 0.840 / 0.834 \\
ET-Hybrid & 0.714 / 2.234 & 0.712 / 1.343 & 0.731 / 0.834 \\
\bottomrule
\end{tabular}
}

\scriptsize
Panel A levels use a random source and per-target probe allocation, differ from ET-PPC in source selection and observation set, details in \S\ref{sec:ablation_transfer_independent}.
ET-Hybrid is an ablation variant, see \S\ref{sec:eval:residual}.
\end{table}

\subsubsection{Independent reconstruction vs. evidence transfer}\label{sec:ablation_transfer_independent}
Panel~A of Table~\ref{tab:reno-p1-ablation} compares three reconstruction modes under the same budget on Reno-P1:
L1 predicts each target directly from environment-diverse probes;
L2 uses only the scaled source (no residual model);
L3 uses en\-vi\-ron\-ment-diverse probing plus distribution matching without transfer.
Panel A uses a common per-target probe allocation and a random source; its comparison therefore isolates the reconstruction modes within this allocation rather than against ET-PPC's selected source and observation pattern.
Scaled-source L2 has substantially lower reconstruction error than either independent mode at all three budgets shown.
That is, the measured source profile accounts for much of the target's environment-dependent structure, leaving substantially less variation to infer from limited target probes.

\subsubsection{Residual prediction: reconstruction gain, budget-dependent ranking effect}\label{sec:eval:residual}
Full ET-PPC achieves lower reconstruction error than transfer-only L2 at the two larger budgets shown, but higher error at the smallest budget. Given the source and observation-set differences noted above, this pattern is consistent with residual recovery becoming useful once sufficient target probes are available.
For ranking, L2 achieves higher \(\tau_b\) than full ET-PPC at the budgets shown.
To isolate the cause, ET-Hybrid (Panel~B) keeps ET-PPC's observations and per-environment reconstruction but computes aggregate scores from the transfer term only.
The effect is budget-dependent.
At 5\%, dropping the residual term from aggregates improves $\tau_b$ on all three full-grid datasets at identical MAE.
At 10--15\% the effect reverses on Reno-P1, where the residual contribution offsets transfer error.
Together, these results show that the source profile captures the shared component, while reliable recovery of the remaining candidate-specific variation requires sufficient target-probe coverage.

\subsubsection{Source selection impact}

Comparing ET-PPC and ET-Random (Table~\ref{tab:reno-p1-ablation} Panel~B and Table~\ref{tab:eval-compact-panels}), ET-PPC improves both metrics at every Reno-P1 budget shown and improves both mean metrics across datasets at 10\% budget.
This improvement is consistent with the source-selection objective that better-matched sources leave smaller target-specific residuals, reducing the variation that must be recovered from limited target probes without additional measurements.

\subsection{Boundary, sensitivity, and generality}

\subsubsection{Source number impact}\label{sec:source_impact}\label{sec:source_number}

\begin{figure}[t]
    \centering
    \subfloat[Source-number impact. More sources help only when sufficient budget remains for target probing.
    \label{fig:sourceNumber}]{
        \includegraphics[width=0.46\linewidth]
        {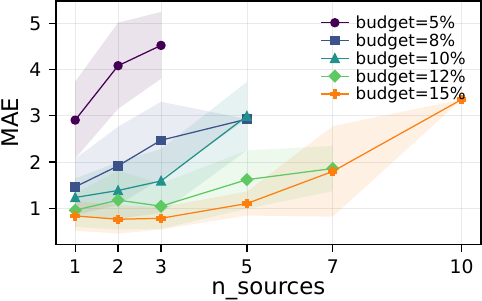}
    }
    \hfill
    \subfloat[Within-LLM and cross-LLM similarity on CUBIC.
    Generator identity has little effect.
    \label{fig:llm_generator}]{
        \includegraphics[width=0.46\linewidth]
        {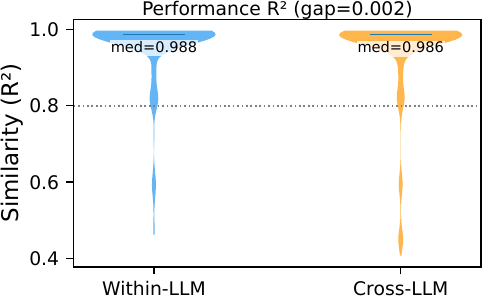}
    }
    \caption{Sensitivity and generality of EvalTransfer.
    (a) The source-number tradeoff depends on the target-probing budget.
    (b) Candidate similarity is nearly unchanged between within-LLM and cross-LLM pairs.}
    \label{fig:sensitivity_generality}
\end{figure}

To evaluate the budget--source tradeoff, we vary the number of fully evaluated source candidates used by ET-PPC.
Additional sources can reduce source-target mismatch, but each source consumes a full-environment evaluation budget.
Fig.~\ref{fig:sourceNumber} shows the effect on MAE.
We observe the same qualitative tradeoff for ranking $\tau_b$: at 5\% budget it decreases to about 0.3, with three sources.
Adding sources can hurt under low budgets: at 5\%, MAE increases from about 3 with one or two sources to more than 4 with three, because every added source row reduces the per-target probe budget.
At 8\% and 10\%, one source still gives the best or near-best result; at 12\% and 15\%, small multi-source configurations can help, but too many sources again reduce the remaining target-probe budget.
One source is therefore a strong default across the measured budget range.

\subsubsection{Transfer suitability and fallback}\label{sec:eval:dissimilarity}

\begin{table}[t]
\centering
\footnotesize
\setlength{\tabcolsep}{3.5pt}
\renewcommand{\arraystretch}{0.92}
\caption{
\small
Fallback boundary, aggregate-score error, and rank displacement (ET-PPC, 10\% budget).
Fallback fires when the probe-set ratio $\widehat{\alpha}$ of \textnormal{\S}\ref{sec:failure_detection} reaches one; $n$ is the number of fallback targets.
MAE is aggregate-score error; $|\Delta r|$ is mean absolute rank displacement.
}
\label{tab:fallback-summary}
\begin{tabular}{lcccccc}
\toprule
Dataset & Rate & $n$ & MAE$_{\mathrm{fb}}$ & MAE$_{\mathrm{tr}}$ & $|\Delta r|_{\mathrm{fb}}$ & $|\Delta r|_{\mathrm{tr}}$ \\
\midrule
Reno-P1 & 6.1\%  & 4 & 6.80 & 1.01 & 1.5 & 5.4 \\
Reno-P2 & 5.9\%  & 3 & 3.62 & 1.47 & 3.0 & 2.6 \\
Reno-P3 & 12.5\% & 7 & 2.77 & 1.59 & 1.4 & 2.3 \\
CUBIC   & 1.6\%  & 1 & 9.39 & 0.75 & 0.0 & 9.3 \\
BBR     & 0.0\%  & 0 & --   & 0.79 & --  & 3.3 \\
\bottomrule
\end{tabular}
\end{table}

Fallback rates are lowest on BBR and CUBIC and higher on the Reno pools, while most targets remain transfer-suitable under the probe criterion. Table~\ref{tab:fallback-summary} shows that fallback targets have larger aggregate-score errors than transfer-suitable targets, indicating that their candidate-level scores are harder to estimate from the available evidence. Their rank displacement remains relatively limited, showing that larger score error does not necessarily produce large changes in candidate ordering.

\subsubsection{Generality and the source of family resemblance}\label{sec:eval:Generality}
We test whether family resemblance persists across metrics, prompts, and LLM generators, and examine what contributes to the shared structure exploited by EvalTransfer.

\begin{figure}[t]
    \centering
    \subfloat[Metric generality on Reno-P1. Throughput has the highest median pairwise similarity; queueing delay has the lowest.\label{fig:perf_metrics}]{
        \begin{minipage}{0.22\textwidth}
        \centering
        \includegraphics[width=\linewidth]{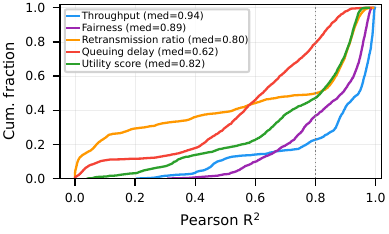}
        \end{minipage}
    }
    \hfill
    \subfloat[CDF of pairwise similarity of Reno candidates under three prompts. Candidate similarity holds across prompts.\label{fig:Generalityprompts}]{
        \begin{minipage}{0.22\textwidth}
        \centering
        \includegraphics[width=\linewidth]{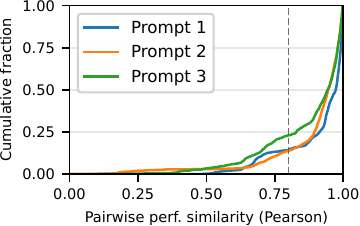}
        \end{minipage}
    }
    \caption{Generality across metrics and prompts.}
    \label{fig:generality-summary}
\end{figure}

\textbf{Prompts and generators.}
The family resemblance persists under all three generation objectives (Fig.~\ref{fig:Generalityprompts}). Under P1 and P2, 75--85\% of candidate pairs have Pearson correlation above 0.8; P3 produces greater spread, with approximately 25\% below 0.8. Within the CUBIC pool, generator identity has little effect: within-LLM and cross-LLM median squared Pearson correlation values are 0.988 and 0.986, respectively (Fig.~\ref{fig:llm_generator}). These results suggest that generator identity is not the dominant source of similarity within the CUBIC pool.

\textbf{Environment-driven and metric-dependent structure.}
For each candidate, we fit an environment-only regression from bandwidth, RTT, loss, flow count, and buffer size to its throughput over the complete environment grid.
We define $R^2_{\mathrm{env}}$ as the squared Pearson correlation between the fitted and measured throughput profiles.
The median $R^2_{\mathrm{env}}$ is 0.760 for Reno-P1, 0.803 for CUBIC, and 0.988 for BBR.
Together with the strong cross-candidate correlations above, these values are consistent with environment response contributing substantially to the shared throughput structure.
This structure is metric-dependent (Fig.~\ref{fig:perf_metrics}): median squared Pearson correlation is highest for throughput (0.94), followed by fairness (0.89), utility (0.82), retransmission ratio (0.80), and 0.62 for queueing delay.

\textbf{Implication for CCA pool evaluation.}
Across the environment grid, operating environments account for substantial variation shared across candidate profiles, while candidate-specific differences remain.
EvalTransfer reuses the shared response captured by a measured source profile and concentrates target measurements on these differences.
Because the remaining differences depend on the candidate pool and performance objective, EvalTransfer uses adaptive probing and transfer-suitability checking to determine when source evidence can be reused.

\section{Discussions, limitations, and future work}\label{sec:discussion}

EvalTransfer is least effective under two conditions: at very small budgets, where the fully evaluated source row consumes a substantial share of the budget ( $\approx30\%$ at 5\%), leaving few target probes to characterize candidate-specific differences; and for source--target pairs where source evidence does not sufficiently simplify target prediction.
These cases reflect the central boundary of evidence reuse: its benefit depends on family resemblance at the pool level and source suitability for each target.
For targets that trigger fallback, Table~\ref{tab:fallback-summary} shows larger numerical error but relatively small rank displacement, suggesting that reconstruction difficulty can have limited effect on candidate ordering.
Parallelization reduces wall-clock time while leaving total emulation work unchanged.
Applying the same evaluation principle to other generated executable algorithms requires analogous shared behavioral structure and domain-appropriate behavioral evidence.

\section{Related work}\label{sec:relatedwork}

\noindent \textbf{Network and CCA Evaluation.}
Pantheon~\cite{Pantheon} and Mahimahi~\cite{mahimahi} provide reproducible CCA-evaluat-ion environments, CCfuzz~\cite{CCfuzz} searches for failure cases, and ML surrogates such as DeepQueueNet~\cite{DeepQueueNet_sigcomm22}, MimicNet~\cite{MimicNet_sigcomm21}, RouteNet-Erlang~\cite{RouteNetErlang_infocom2022}, and m3~\cite{m3_SIGCOMM24} reduce simulation cost through learned performance models.
EvalTransfer retains the emulator and reduces runs through cross-candidate measurement reuse; Mahak~\cite{Mahak_ICNP25} and He et al.~\cite{he2025congestion_arxiv} are the closest evaluation systems, whose row- and column-wise reductions are contrasted with EvalTransfer in \S\ref{sec:existing-limit}.

\noindent \textbf{Transfer learning for expensive evaluation.}
Prior work reduces performance-evaluation cost by transferring invariant causal structure across environments~\cite{10.1145/3620678.3624791} or learned performance models across hardware environments~\cite{10.1109/SEAMS.2017.11,10.5555/3155562.3155625}.
EvalTransfer transfers a fully measured source profile and reconstructs the target by rescaling source measurements and predicting a small residual.

\section{Conclusion} \label{sec:Conclusion}

LLM-driven generation of executable algorithms can shift the bottleneck from candidate generation to behavioral evaluation; we study this problem through generated CCA pools.
EvalTransfer reuses source evidence for shared behavioral structure, allowing limited target measurements to focus on candidate-specific differences, while checking source suitability and falling back to independent reconstruction when needed.
Across our datasets, EvalTransfer reduces emulation cost while preserving Ranking Fidelity and Profile Fidelity.
More broadly, these results support a general evaluation principle: when a candidate pool exhibits reusable shared behavior, existing evidence can cover the common component while new measurements focus on the differences that distinguish individual candidates.

\section{Use of GenAI Disclosure}\label{sec:AIdisclosure}

The LLMs used to generate CCA candidates are research subjects. Qwen-2.5-72B and Llama-3.1-70B were accessed through Ollama, while Claude-Sonnet-4.6, GPT-5.1, and Gemini-2.5-Pro were accessed through their official APIs.

Codex and Claude Code assisted with implementing baselines for which public source code was unavailable~\cite{Mahak_ICNP25, he2025congestion_arxiv}. The authors first derived algorithm drafts from the descriptions and formulas in the original papers, and then used the coding agents to implement them within the authors' existing evaluation framework. The authors reviewed the generated code against the original papers and formulas and validated the resulting data.

\section*{Acknowledgement}

This work was supported in part by NSF 2124116, and UNL Research and Innovation Grant 2026.

\bibliographystyle{IEEEtran}
\bibliography{references}

\end{document}